\documentclass[12pt]{article}
\usepackage{etex}
\usepackage{epsfig}
\usepackage{epsf}
\usepackage{latexsym}
\usepackage{amsfonts,amssymb,amsmath} 
\usepackage{mathtools}
\usepackage{color}
\usepackage[a4paper,vmargin=3cm,hmargin=2.1cm]{geometry}
\usepackage{tikz}
\usepackage[all]{xy}
\epsfverbosetrue
\newcommand{\de}{\hbox{\rm{d}}}

\newcommand{\pa}{\partial}

\newcommand{\lb}{\left[}
\newcommand{\rb}{\right]}
\newcommand{\lp}{\left(}
\newcommand{\rp}{\right)}

\newcommand{\dpp}{\vcentcolon}
\newcommand{\bb}{\begin{eqnarray}}
\newcommand{\ee}{\end{eqnarray}}
\newcommand{\eee}{\nonumber\end{eqnarray}}
\newcommand{\qq}{\quad}

\newcommand{\nc}{\newcommand}
 \nc{\alf}{\alpha} \nc{\La}{\Lambda}
  \nc{\ze}{\zeta}
\nc{\tht}{\theta} \nc{\T}{\Theta} \nc{\be}{\beta}  \nc{\eps}{\epsilon} 
\nc{\ga}{\gamma}  \nc{\De}{\Delta} 
 \nc{\G}{\Gamma}  \nc{\vphi}{\varphi}
 \nc{\si}{\sigma}  \nc{\ka}{\kappa}   \nc{\Si}{\Sigma} 
\nc{\om}{\omega}  
\nc{\chic}{\widehat{\chi}}

\nc{\qqq}{\quad\quad}               

 \nc{\Om}{\Omega}
\nc{\nf}{\infty}   \nc{\dl}{\mathop{\smash{\cal L}}}  \nc{\black}{\rule{3mm}{3mm}}
\nc{\ol}{\overline}        \nc{\und}{\underline} 
\nc{\beq}{\begin{equation}}  \nc{\eeq}{\end{equation}}  \nc{\pt}{\partial}  
   \nc{\dst}{\displaystyle}  \nc{\na}{\nabla} 
\nc{\nnb}{\nonumber}    \nc{\bs}{\backslash}        \nc{\mb}{\mathbb}   
\nc{\sn}{{\rm sn}\,} \nc{\cn}{{\rm cn}\,}     \nc{\dn}{{\rm dn}\,} \nc{\nin}{\noindent}
\nc{\ti}{\tilde}   \nc{\wti}{\widetilde}   \nc{\h}{\hat}  \nc{\wh}{\widehat}
\nc{\tpsi}{\wti{\psi}}   \nc{\tphi}{\wti{\phi}}  \nc{\tH}{\wti{H}} 
\nc{\arc}{{\rm arc}\,}
\newcounter{muni}
\newenvironment{remunerate}{\begin{list}{{\rm \arabic{muni}.}}
{\usecounter{muni}
\setlength{\leftmargin}{0pt}\setlength{\itemindent}{38pt}}}{\end{list}}

\nc{\brm}{\begin{remunerate}}   \nc{\erm}{\end{remunerate}}

\nc{\stg}{\mathop{\smash{*}}}
\nc{\st}{\mathop{\smash{\delta}}}
\nc{\barr}{\begin{array}}   \nc{\earr}{\end{array}}   \nc{\dg}{\dagger}
\nc{\mtvb}{\mathversion{bold}}   \nc{\mtvn}{\mathversion{normal}}

\begin{document}

\thispagestyle{empty}

\begin{center}
${}$
\vspace{3cm}

{\Large\textbf{On `precessing'  Bianchi I universes }} \\

\vspace{2cm}

{\large

Thomas Sch\"ucker\footnote{
Aix Marseille Univ, Universit\'e de Toulon, CNRS, CPT, IPhU, Marseille, France\\\indent\qq
thomas.schucker@gmail.com }
}

\vspace{3cm}

{\large\textbf{Abstract}}
\end{center}

We try to generalize axial Bianchi I universes to make their privileged direction time dependent. This time dependence turns out to be dynamical in the sense that it is determined by Einstein's equations from initial conditions. However the time dependence breaks the axial symmetry.

Tri-axial Bianchi I universes avoid this problem, but make computations more difficult.

\vspace{2cm}

\vspace{4cm}


\section{Introduction}

When trying to fit axial Bianchi I universes with positive cosmological constant and comoving dust to the Gaia data of quasar drifts two tensions arise \cite{vat}. {\it (i)}  Wald's theorem \cite{wald}  states that the anisotropy vanishes exponentially fast with cosmic time. This implies that the amplitude of the electric quadrupole must increase with the redshift of the quasars, but observationally it does not increase sufficiently fast. {\it (ii)} Axial Bianchi I universes only feature an electric quadrupole, whereas the Gaia data show a magnetic quadrupole with an amplitude comparable to the electric one. This prompted Valeri Makarov to ask the question: {\it Can the privileged direction in axial Bianchi I universes be time dependent?}

 We will exhibit such a time dependence and show that:
 \begin{itemize}\item
  It is dynamical in the sense that it derives from Einstein's equations uniquely given two initial angular velocities.
  \item
It breaks the axial Killing vector.
\end{itemize}

\section{Axial Bianchi I with dynamical direction of anisotropy}

\noindent
 Consider the axial Bianchi I universe \cite{Bianchi,lemaitre} with metric,
 \bb 
 \de \tau^2 = \de t^2 - a(t)^2\lb\de \tilde x^2
+\de \tilde y^2\rb- c(t)^2\,\de \tilde z^2,\qq a(t),\,c(t)>0.\label{bianchi}
\ee
It has two scale factors, $a(t)$ and $c(t)$, and a privileged direction, the $\tilde z$-axis. 
It also has four Killing vectors, three translational ones,
$\pa_{\tilde x},\,\pa_{\tilde y},\,\pa_{\tilde z}$, and the axial one  $\tilde x\pa_{\tilde y}-\tilde y\pa_{\tilde x}$ generating rotations around the privileged direction.

By construction the privileged direction and the Killing vectors are time-independent. 

We would like to generalize the model to admit a time-dependent privileged direction.

\subsection{1+2 dimensions}

For a warm-up we suppress the $\tilde x$-axis and work in $1+2$ dimensions with metric tensor,
 \bb 
 \tilde g_{\mu \nu} = 
 \begin{pmatrix}
 1&0&0\\
 0&- a(t)^2&0\\
 0&0&- c(t)^2
 \end{pmatrix}.
\label{bianchi-x}
\ee
Let us rotate the privileged axis by a time-dependent angle $\beta (t)$. To simplify notations we do not write the time-dependencies anymore. We define,
\bb
\begin{pmatrix}
 y\\z
\end{pmatrix}
\dpp=
S
\begin{pmatrix}
\tilde y\\ \tilde z
\end{pmatrix},\qq
S\dpp=\begin{pmatrix}
\cos\beta &-\sin\beta \\
\sin\beta &\ \ \,\, \cos\beta  
\end{pmatrix},\qq
g^{(2)}\dpp=S\,\tilde g^{(2)}S^T,
\ee
where $\tilde g^{(2)}$ and $g^{(2)}$ are (the negatives of) the spatial parts of the metric tensors (\ref{bianchi-x}) and (\ref{bianchi-x-t}),
\bb
 g_{\mu \nu} = 
 \begin{pmatrix}
 1&0&0\\[2mm]
 0&- a^2+ \Delta\,\sin\!^2\beta& -\Delta\,\sin\beta\,\cos\beta \\[2mm]
 0&-\Delta\,\sin\beta\,\cos\beta&- c^2-\Delta\,\sin^2\!\beta
 \end{pmatrix},
 \label{bianchi-x-t}
\ee
where we used the abbreviation $\Delta \dpp=a^2-c^2$.

Note that the two metric tensors (\ref{bianchi-x}) and (\ref{bianchi-x-t}) are {\it not} related by the coordinate transformation,
\bb
t=\bar t,\qq 
y=\cos\beta\, \bar y-\sin\beta\, \bar z,\qq
z=\sin\beta\, \bar y+\cos\beta\, \bar z.
\ee
Applied to the metric tensor (\ref{bianchi-x-t}) this transformation produces the same metric, but written in the barred coordinates:
\bb 
 \de \tau^2 = 
 \lp1-\beta '^2\,\lb c^2 {\bar y}^2+
  a^2 {\bar z}^2
 \rb\rp 
 \de t^2 
 +2\beta 'a^2{\bar z}^2\,\de t\,\de{\bar y}
 -2\beta 'c^2{\bar y}^2\,\de t\,\de{\bar z}
 - a^2 \de {\bar y}^2- c^2\,\de {\bar z}^2,
\label{different}
\ee
where we denote the derivative with respect to cosmic time by a prime, $\cdot '\dpp =\de/\de t$.

Still on the kinematical side: we note that both metrics (\ref{bianchi-x}) and (\ref{bianchi-x-t}) are homogeneous with the time-independent Killing vectors of translations, $\pa_{\tilde y},\,\pa_{\tilde z}$ and $\pa_{y},\,\pa_{ z}$ respectively. To try and construct a time-dependent Killing vector we will have to go back to $1+3$ dimensions.

Now on the dynamical side: we compute the non-vanishing components of the Einstein tensor of the metric (\ref{bianchi-x-t}),
\bb
G_{tt}\!\!\!&=&\!\!\!H\,H_c-{\textstyle\frac{1}{4}} \,\frac{\Delta ^2}{a^2c^2}\,\beta '^2, 
\\[2mm]
G_{yy}\!\!\!&=&\!\!\!-c^2 (H'+H^2)\sin^2\!\beta-a^2 (H_c'+H_c^2)\cos^2\!\beta
-{\textstyle\frac{1}{2}}
\lb
 a^2(3H-H_c)+c^2(H-3H_c)
 \rb \sin(2\beta )\,\beta '
\nonumber \\[2mm]
&&-{\textstyle\frac{1}{4}}\Delta
\lb
\lp 1+3a^2/c^2\rp\cos^2\!\beta 
- \lp 1+3c^2/a^2\rp\sin^2\!\beta 
\rb\beta '^2
-{\textstyle\frac{1}{2}}\Delta\sin(2\beta )\,\beta '' ,
\\[2mm]
G_{zz}\!\!\!&=&\!\!\!-c^2 (H'+H^2)\cos^2\!\beta-a^2 (H_c'+H_c^2)\sin^2\!\beta
+{\textstyle\frac{1}{2}}
\lb
 a^2(3H-H_c)+c^2(H-3H_c)
 \rb \sin(2\beta )\,\beta '
\nonumber \\[2mm]
&&+{\textstyle\frac{1}{4}}\Delta
\lb
\lp 1+3c^2/a^2\rp\cos^2\!\beta 
- \lp 1+3a^2/c^2\rp\sin^2\!\beta 
\rb\beta '^2
+{\textstyle\frac{1}{2}}\Delta\sin(2\beta )\,\beta '' ,
\\[2mm]
G_{yz}\!\!\!&=&\!\!\!{\textstyle\frac{1}{2}} \lb c^2 (H'+H^2)-a^2 (H_c'+H_c^2)\rb\sin(2\beta )
+{\textstyle\frac{1}{2}} \lb a^2(3H-H_c)+c^2(H-3H_c)
 \rb \cos(2\beta )\,\beta '
 \nonumber \\[2mm]
 &&
 -{\textstyle\frac{1}{4}}\Delta\lb1+\,\frac{a^2}{c^2}\,+\,\frac{c^2}{a^2}\rb\sin(2\beta )\,\beta '^2
 -{\textstyle\frac{1}{2}} \Delta\cos(2\beta )\,\beta ''  ,
\ee
with two Hubble parameters, $H\dpp=a'/a$ and
$H_c\dpp=c'/c$.The Einstein tensor of the metric (\ref{bianchi-x}) is obtained from the former one by setting $\beta \equiv 0$.

Without loss of generality we may set $\beta (t_0)=0$ as `initial' condition today $t_0$ and are left with one additional relevant  `initial' condition $\beta '(t_0)=\dpp \beta'_0 $. Then Einstein's equations with positive cosmological constant and co-moving dust in the coordinates $(t,y,z)$  indeed determine uniquely the dynamics of the privileged direction $\beta (t)$ as a function of cosmic time. For $\beta'_0 =0$ the 1+2 dimensional Bianchi I universe with its time-independent privileged direction is recovered.

\subsection{1+3 dimensions, one angle}

Let us re-establish the $x$-axis,
\bb
\begin{pmatrix}
 x\\y\\z
\end{pmatrix}
\dpp=
S
\begin{pmatrix}
\tilde x\\\tilde y\\ \tilde z
\end{pmatrix},\qq
S\dpp=\begin{pmatrix}
1&0&0\\
0&\cos\beta &-\sin\beta \\
0&\sin\beta &\ \ \,\, \cos\beta  
\end{pmatrix},\qq
g^{(3)}\dpp=S\,
\begin{pmatrix}
a^2&0&0\\
0&a^2 &0 \\
0&0 &c^2  
\end{pmatrix}
S^T.
\ee
In the coordinates $(t,\,x,\,y,\,z)$ we obtain the metric tensor,
\bb
 g_{\mu \nu} = 
 \begin{pmatrix}
 1&0&0&0\\[2mm]
  0&- a^2&0&0\\[2mm]
 0&0&- a^2+ \Delta\,\sin^2\beta& -\Delta\,\sin\beta\,\cos\beta \\[2mm]
 0&0&-\Delta\,\sin\beta\,\cos\beta&- c^2-\Delta\,\sin^2\beta
 \end{pmatrix}.
 \label{bianchi-t}
\ee
The three translational Killing vectors, $\pa_{x},\, \pa_{y},\,\pa_{ z}$ are untouched by the time-dependent rotation with angle $\beta (t)$. However there is no fourth Killing vector except in trivial cases with time-independent $\beta$.

The non-vanishing components of the Einstein tensor now read,
\bb
G_{tt}\!\!\!&=&\!\!\!H\,(H+2H_c)-{\textstyle\frac{1}{4}} \,\frac{\Delta^2}{a^2c^2}\,\beta '^2, 
\\[2mm]
G_{xx}\!\!\!&=&\!\!\!-a^2\,(H'+H_c'+H^2+HH_c+H_c^2)-{\textstyle\frac{1}{4}} \,\frac{\Delta^2}{c^2}\,\beta '^2, 
\\...&&\nonumber 
\ee

\subsection{1+3 dimensions, two angles}

Naturally axial Bianchi universes have a second dynamical angle $\alpha (t)$ rotating the $\tilde x$-$\tilde z$ plane:
\bb
\begin{pmatrix}
 x\\y\\z
\end{pmatrix}
\dpp=
R
\begin{pmatrix}
\tilde x\\\tilde y\\ \tilde z
\end{pmatrix},\qq
R\dpp=\begin{pmatrix}
\cos\alpha &0&-\sin\alpha \\
0&1 &0 \\
\sin\alpha &0 &\ \ \,\, \cos\alpha   
\end{pmatrix}.
\ee
We define,
\bb
g^{(3)}\dpp=RS\,
\begin{pmatrix}
a^2&0&0\\
0&a^2 &0 \\
0&0 &c^2  
\end{pmatrix}
S^TR^T,
\ee
and in the coordinates $(t,\,x,\,y,\,z)$ we obtain the metric tensor,
\bb
 g_{\mu \nu} = 
 \begin{pmatrix}
 1&0&0&0\\[2mm]
  0&- a^2+\Delta \sin^2\!\alpha \cos^2\!\beta &
  \Delta \sin\alpha \sin\beta  \cos\beta &
  -\Delta\sin\alpha \cos\alpha \cos^2\!\beta
  \\[2mm]
 0&
 \Delta \sin\alpha \sin\beta  \cos\beta  &- a^2+ \Delta\sin^2\!\beta& -\Delta\cos\alpha \sin\beta  \,\cos\beta \\[2mm]
 0&-\Delta\sin\alpha \cos\alpha \cos^2\!\beta&
 -\Delta\cos\alpha \sin\beta  \,\cos\beta&
 - c^2\!-\Delta(1-\cos^2\!\alpha \cos^2\!\beta)
 \end{pmatrix}\!.
 \label{bianchi-ta}
\ee

\section{Tri-axial Bianchi I with orthogonal, but dynamical eigen-directions }

The loss of the axial Killing vector under dynamical rotations of the privileged direction forces us to go to tri-axial Bianchi I universes with their three dynamical scale factors, $a(t),\,b(t),\,c(t)$, three time-independent Killing vectors, $\pa_x,\,\pa_y,\,\pa_z$, and now three dynamical angles, $\alpha (t),\,\beta (t),\,\gamma (t)$, rotating the three orthogonal eigen-directions.
These universes confront us with one kinematical and two dynamical questions:

\begin{itemize}\item
Do the dynamical angles generate magnetic quadrupoles in the drift of extra-galactic sources?
\end{itemize}
Without the dynamical angles the solutions of Einstein's equations with positive cosmological constant and co-moving dust are known explicitly \cite{stv}. 
\begin{itemize}\item
Can we generalize these solutions to include the dynamical angles?
\item
Do these solutions circumvent  Wald's theorem?
\end{itemize}
If all three answers are positive then these universes deserve to be confronted to the Gaia data of quasar drifts.

\end{document}